\documentclass[12 pt]{article}
\usepackage[backend=biber,style=numeric,citestyle=numeric-comp,sorting=none,maxnames=99,sortcites=true
]{biblatex}
\usepackage{xcolor}
\usepackage{authblk}
\usepackage{epigraph}
\usepackage[a4paper, total={7in, 10in}]{geometry}
\usepackage{csquotes}
\usepackage[utf8]{inputenc}
\usepackage[OT1]{fontenc}
\usepackage[english]{babel}
\usepackage{dsfont}
\usepackage{amsfonts}
\usepackage{amsmath}
\usepackage{bbm}
\usepackage{tcolorbox}
\usepackage{graphicx}
\usepackage{tkz-tab}
\usepackage{dsfont}
\usepackage{biblatex}
\usepackage{hyperref}
\usepackage[noabbrev]{cleveref}

\NewDocumentCommand{\mref}{m}{\quinn_mref:n {#1}}
\usepackage{float}

\usepackage{stmaryrd}
\usepackage{comment}
\usepackage{braket}
\DeclareFieldFormat[article,inbook,incollection,inproceedings,thesis,unpublished]{title}{\mkbibquote{#1}}
\DeclareFieldFormat[article,inbook,incollection,inproceedings]{volume}{\textbf{#1}}
\DeclareFieldFormat[article,inbook,incollection,inproceedings]{pages}{#1}
\renewbibmacro{in:}{}

\DeclareFieldFormat[article]{title}{``#1''}
\usepackage{orcidlink}
\usepackage{multirow}
\usepackage[normalem]{ulem}
\usepackage{subcaption}

\title{An operator-valued generalization of Whitney numbers of the second kind arising from the normal ordering problem\vspace*{0.5cm}}

\author[,1]{\textbf{A. Ouahhabi\,\orcidlink{0009-0004-9581-5030}}\thanks{Corresponding author: ayoubouahhabi2001@gmail.com}}
\author[,1]{\textbf{A. Habib},\orcidlink{0009-0008-1179-2484} \thanks{anass.habib.m24@ump.ac.ma}}
\author[,1]{\textbf{E. H. Tahri\,\orcidlink{0009-0004-2418-1202}}\thanks{e1.tahri@ump.ac.ma}}

\affil[1]{University Mohamed First, Faculty of Sciences, Laboratory of Physics of Matter and Radiation, BP 717, Oujda, Morocco}
\date{\today}
\begin{document}
\maketitle
\begin{abstract} 
In this paper, we consider an operator-valued generalization of the Whitney numbers of the second kind by solving the normal ordering problem based on the generalized Heisenberg algebra. Several fundamental properties for these operators are established including recurrence relations, explicit formulas, generating functions and connection with generalized Stirling operators. Their Fock representation yields diagonal matrices whose entries are referred to as the generalized Whitney numbers of the second kind, and the equivalent proprieties of these numbers are described explicitly. 
The developed framework encompasses the standard Heisenberg algebra, recovering the Whitney numbers as a special case. Furthermore, it can be extended to nonlinear quantum systems described by specific generalized Heisenberg algebras. In this context, we discuss in detail these generalized operators and numbers for  the (q)-deformed quantum oscillator and the infinite square-well potential.

\end{abstract}


\section{Introduction}

The interplay between combinatorics and quantum mechanics was initiated by the seminal work of Katriel \cite{katriel1974combinatorial}, who showed that the Stirling numbers of the second kind, which count the partitions of an $n$-element set into $k$ nonempty, unlabeled blocks, naturally arise in the bosonic normal-ordering problem for the $n-$th power of the number operator $N=a^\dagger a$, where $a$ and $a^\dagger$ generate the Heisenberg algebra satisfying  $[a,a^\dagger]=1$.
This observation established a fruitful connection between combinatorial structures and operator calculus in quantum mechanics.
Following this seminal result, considerable research has been devoted to extending and deepening this connection in various directions \cite{katriel1983normal, blasiak2005combinatorics, blasiak2010combinatorial, blasiak2011combinatorial, mansour2016commutation}. One line of research has focused on the normal ordering of more general operator functions $F(a,a^\dagger)$, leading to the emergence of other combinatorial families 
\cite{varvak2005rook, mangontarum2015q, mangontarum2017some, kim2022some, kim2023generalized, maier2024102678gennumber}. Another direction has involved generalizing the underlying Heisenberg algebra through $q$-deformations \cite{arik1976hilbert, macfarlane1989q, biedenharn1989quantum}, thereby giving rise to $q$-analogues of the corresponding combinatorial numbers \cite{katriel1992normal2, katriel1995ordering, katriel1998stirling, schork2003combinatorics, schork2006normal, blasiak2004deformed, mendez2008q}.
Along the latter line, in \cite{ouahhabi2024generalized} and \cite{HABIB2026131948}, the authors employed the generalized Heisenberg algebra (GHA) introduced in \cite{curado2000thermodynamic, curado2001multi} as an underlying algebraic framework for extending the normal-ordering approach, leading to an operator-valued generalization of the Stirling numbers. 

In the present work, we adopt the same underlying framework as in \cite{ouahhabi2024generalized} and develop an operator-valued generalization of the Whitney numbers of the second kind. Initially introduced by Whitney \cite{whitney1932logical} and subsequently developed through the work of Rota \cite{rota1964foundations}, these numbers and their various q-analogues 
are largely studied in combinatoric framework \cite{dowling1973class, benoumhani1996whitney, corcino2018some, corcino2019q}. Their connection with the normal ordering problem as well as that of their q-analogues have been studied in \cite{mangontarum2015q, mangontarum2017some}.
Here we consider the  normal-ordered expansion of $(s\, a^\dagger a+[1]_f(H))^n$, whose coefficients are themselves analytic functions of the Hamiltonian $H$ generalizing the known Whitney numbers of the second kind. We refer to these valued-operator coefficients as generalized Whitney operators of the second kind, we then establish
several of their fundamental properties, including recurrence relations, explicit formulas, generating functions and connection with generalized Stirling operators. 
In the Fock space representation of the GHA, these operators are represented by diagonal matrices, whose diagonal entries define the so called generalized Whitney numbers. We explicitly establish the corresponding properties of these numbers as inherited from the properties of the associated operators. The considered framework allows to recover the ordinary Whitney numbers by choosing the characteristic function of the GHA as $f(H)=H+1$, which yields the standard Heisenberg algebra. In this specific case, the operator-valued nature of the Whitney numbers is retained, contrary to what is known in the literature, as they reduce to multiples of the identity operator, with the corresponding multiplicative factors given precisely by the ordinary Whitney numbers.
Moreover, the same framework can be applied to any nonlinear quantum system whose spectrum can be generated through the characteristic function associated with the corresponding GHA. To illustrate what can be achieved concretely with this framework beyond the quantum harmonic oscillator, we apply it to two prominent examples of GHA associated with nonlinear quantum systems. In the first example, we study in detail the case associated with the Arik–Coon (q)-deformed quantum harmonic oscillator and compare our results with those available in the literature. In this case as well, our approach leads to operator-valued quantities, rather than the scalar (q)-analogues of the Whitney numbers usually considered in the literature. In the second example, we consider in detail the infinite square-well potential. In this case, the generalized Whitney numbers of the second kind are obtained as functions of a parameter. Upon assigning specific values to this parameter, the resulting sequences reproduce numerous integer sequences listed in the OEIS database.

The paper is organized as follows. In section 2, we review the generalized Heisenberg algebra in terms of the quantum operator function as well as its Fock representation. In Section 3, we investigate the generalized Whitney operators of the second kind, their corresponding generalized Whitney numbers in the Fock space as well as their connection with the generalized Stirling operators. In Section 4, we apply the general formalism to concrete examples by specifying the characteristic function of GHA, namely, the q-deformed Heisenberg algebra and the infinite square-well potential.  Finally, Section 5 is devoted to a summary of the main results and concluding remarks.

\section{Preliminaries on generalized Heisenberg algebra}
\subsection{Generalized Heisenberg algebra}
 Let us start by  reviewing the generalized Heisenberg algebra (GHA)  introduced by E. M. Curado and Rego-Monteiro in \cite{curado2001multi,curado2000thermodynamic} and recently reformulated in terms of the so called quantum operator functions in \cite{ouahhabi2024generalized}. It consists of an algebra generated by an annihilation operator $a$, its adjoint creation operator $a^\dagger$ and a Hermitian Hamiltonian $H$ obeying the following commutation relations:
\begin{align}
 \label{GHA1}   \left[a,H\right]&=\left[1\right]_f(H)a,\\
 \label{GHA2}   \left[H,a^\dagger\right]&=a^\dagger \left[1\right]_f(H),\\
  \label{GHA3}  \left[a,a^\dagger\right]&=[1]_f(H),
\end{align}
where $[1]_f(H)=f(H)-H$, and $f(H)$ is an analytic function of the Hamiltonian $H$ called the characteristic function of the GHA. Thus, the quantum operator functions of the first kind for $k\ge 0$ are defined by  \cite{ouahhabi2024generalized}:
\begin{align}\label{qof-1st-kind}     
[k]_f(H)\equiv f^k(H)-H,
\end{align}
where $f^k$ denotes, for $k \in \mathds{N}$, the kth iterate of $f$, namely:
\begin{align}
\label{iteration-f}    f^k(H)= \underbrace{f\circ f \circ \cdots \circ f(H)}_{k-times},
\end{align}
with the convention $f^0(H)=H$. This iteration may be extended to negative integers, for $k<0$, as follows: 
\begin{align}
    f^k(H)=\underbrace{f^{-1}\circ f^{-1}\circ \cdots \circ f^{-1}(H)}_{(-k)-times},
\end{align}
when the inverse of $f$, denoted $f^{-1}$, exists. This leads to define the quantum operator function of the second kind as follows:
\begin{align}
 \label{qof-2nd-kind}   (k)_f(H)\equiv H-f^{-k}(H).
\end{align}
It was established  in \cite{HABIB2026131948} that these quantum operator functions satisfy several important properties, which we recall bellow for later use:
\begin{enumerate}
\item For $k=0$:
\begin{equation}\label{aop-0}
\begin{aligned}
&\left[ 0\right]_f(H)=(0)_f(H)=0. &\qquad\qquad\qquad\qquad\qquad\qquad\qquad\qquad\qquad\qquad\qquad\qquad\qquad\\
\end{aligned}
\end{equation}
\item For $k>0$: 
\begin{equation}\label{QOP-Propt}
\begin{aligned}
&\text{i-} \quad  [k]_f(H)=(k)_f\left(f^k(H)\right), &\qquad\qquad\qquad\qquad\qquad\qquad\qquad\qquad\\
&\text{ii-} \quad (k)_f(H)=[k]_f\left(f^{-k}(H)\right),&\qquad\qquad\qquad\qquad\qquad\qquad\\
&\text{iii-} \quad  (-k)_f(H) = -[k]_f(H),&\qquad\qquad\qquad\qquad\qquad\qquad\\
&\text{iv-} \quad [-k]_f(H) = -(k)_f(H),&\qquad\qquad\qquad\qquad\qquad\\
&\text{v- } \quad [m+n]_f(H) =[m]_f(H) + [n]_f(f^m(H)),&\qquad\qquad\qquad\qquad\qquad
\end{aligned}
\end{equation}
\end{enumerate} 
where $\left[ n\right]_f(f^m(H))=f^{n+m}(H)-f^m(H)$. Furthermore, their commutation relations with powers of the ladder operators, are as follows: 
\begin{subequations}
\begin{align}
{\label{ak-qof1}} { a}^k [n]_f(H) &= [n]_f(f^k(H)){ a}^k,\\
\label{adk-qof}  [n]_{f}(H)({ a}^\dagger)^k &= ({ a}^\dagger)^k  [n]_{f}(f^k(H)),
\end{align}
which implies:
\begin{align}
\label{power-gha1} [a, ({ a}^\dagger)^k] &= ({ a}^\dagger)^{k-1}  [k]_f(H),\\
\label{power-gha2}[{a}^k,{a}^\dagger] &=  [k]_f(H)a^{k-1},\\
\label{H-a-adager} \left[ H, (a^\dagger)^m a^n \right] &=-[n-m]_f(H)(a^\dagger)^m a^n.
\end{align}
\end{subequations}

Note that in this framework, the standard Heisenberg algebra associated with the quantum harmonic oscillator (QHO) is recovered when the characteristic function is specified as:
\begin{align}
\label{osc-cf}    f_{ho}(H)&=H+1,
\end{align}
which has the inverse is $f^{-1}(H)=H-1$. Thus, the kth iterates of both $f^{\pm 1}$, for $k\ge 0$, are as follows:
\begin{align}
\label{kth-QHO-function} f_{ho}^{\pm k}(H)=H\pm k.
\end{align}
Hence, the kth quantum operator functions of both kinds associated with QHO reduce to the integer $k$ times the identity operator $\mathds{1}$, say:
\begin{align}
 \label{osc-qof}   \left[ k\right]_{f_{ho}}(H)= (k)_{f_{ho}}(H)=k\mathds{1}.
\end{align} 
So, upon substitution \eqref{osc-qof} with $k=1$ into \eqref{GHA1}--\eqref{GHA3}, yield the Heisenberg algebra associated with QHO:
\begin{align}
\label{osc-algebra}    [a,H]=a, \qquad [H,a^\dagger]= a^\dagger, \qquad [a,a^\dagger]=1.
\end{align}

To end this section, it is worthwhile to recall that the GHA admits a Casimir operator defined by:
\cite{curado2000thermodynamic,curado2001multi}:
\begin{align}
 \label{Casimir}   C=H-a^\dagger a =f(H) -aa^\dagger.
\end{align}
\subsection{Fock space representation}
The Fock  representation of GHA is realized on the Fock space spanned by the orthonormal basis  $\lbrace| m\rangle, \; m\in\mathbbm{N} \rbrace$ formed the eigenvectors of the  dimensionless Hamiltonian $H$. Writing the eigenvalue equation of $H$ in the form :
\begin{align}
\label{Hamiltonian}    H|m\rangle &= \alpha_k |m\rangle,
\end{align}
where $\alpha_k$ denotes the kth  energy level of the quantum system, as established in \cite{curado2001multi} that the spectrum  are can show that $\{\alpha_k\}$ is generated by iterating  the characteristic function, starting from the  ground state energy $\alpha_0$ as follows:
\begin{align}
\label{recurrence-energy}    \alpha_m =f(\alpha_{m-1})=f^m(\alpha_0).
\end{align}
This implies that the characteristic function of the GHA  can be specified by the knowing energy spectrum of the associated quantum system. In the present work, we assume that the energy spectrum is infinite and strictly increasing ($\alpha_0 < \alpha_1< \cdots <\alpha_m < \cdots$), which implies that the function $f$ is strictly increasing and so there is no $p$ integer such that $f^p(\alpha_0)=\alpha_0$. This implies that the expectation value of the kth quantum operator function:
\begin{equation}\label{moy-qof0}
 \left[ m \right] _f(\alpha_0) = \langle 0| \left[ m\right]_f(H) |0\rangle = \alpha_m - \alpha_0,
 \end{equation}
is non negative and vanishing if and only if $m=0$. Note that it represents the difference between the kth energy level and ground-state one and reduces to  integer $m$ in the case of the QHO as is shown in \eqref{osc-qof} so for this reasons, it is referred to as the $f$-integer.
  
Finally, the action of the ladder operators on the Fock state basis can be deduced by \eqref{GHA1}-\eqref{GHA3}, \eqref{Hamiltonian} and \eqref{moy-qof0} as follows:
\begin{align}
\label{a-FS}    a|m\rangle &= \sqrt{\left[ m\right]_f(\alpha_0)}|m-1\rangle,\\
\label{ad-FS}    a^\dagger |m\rangle &= \sqrt{\left[ m+1 \right]_f(\alpha_0)} \ket{m+1},
\end{align}
where $a\ket{0}=0$ and $[0]_f(H)=0$.
Furthermore, introducing the generalized number operator as $N_f=a^\dagger a $, it follows from \eqref{a-FS} and \eqref{ad-FS}, that:
\begin{align}\label{actN-gha}
        N_f|m\rangle &= [m]_f(\alpha_0) |m\rangle, 
\end{align}
which, observing from \eqref{recurrence-energy}, implies that the Hamiltonian H can be expressed  in terms of N as follows: 
\begin{align}
\label{generalized-Hamil}    H=N_f+\alpha_0, 
\end{align}
Consequently, the Casimir operator given by \eqref{Casimir} reduces to:
\begin{align}\label{casim-f-unit}
    C=\alpha_0\mathds{1}.
\end{align}

In the case of the QHO, the spectrum of the dimensionless Hamiltonian is given by:
\begin{equation}\label{spectQHO}
   \alpha_m=m+\frac{1}{2}, 
\end{equation}
with the ground-state level is given by $\alpha_0=1/2 \,(m=0)$. Hence, the ladder operators given by \eqref{a-FS}-\eqref{ad-FS}, and the generalized number operator given by \eqref{actN-gha}, reduce to the well known ones describing the QHO, namely:
\begin{align}
\label{a-FSqho}    a|m\rangle &= \sqrt{m}\,|m-1\rangle, \quad a\ket{0}=0,\\
\label{ad-FSqho}    a^\dagger |m\rangle &= \sqrt{m+1} \,|m+1\rangle,\\
 N_{f_{ho}}|m\rangle &= m\,|m\rangle.
\end{align}
\section{Operator-valued generalized Whitney numbers of the second kind}
\subsection{Brief review of generalized Stirling operators}

The generalized Stirling operators of the second kind $\mathds{S}_f(n,k,H)$ arise as the coefficients in the normal ordering expansion of the nth power of the $N_f$ \cite{ouahhabi2024generalized}:
\begin{align}
  \label{GSO2}  (a^\dagger a)^n = \sum_{k=0}^{n} \mathds{S}_f(n,k,H) (a^\dagger)^k a^k,
  \end{align}
whereas the generalized Stirling operators of the first kind $\mathbbm{s}_f(n,k,H)$ appear in the inverse expansion expressing  normally ordered monomials $(a^\dagger)^na^n$ as polynomials in terms of powers of $N_f=a^\dagger a$ \cite{HABIB2026131948}:
  \begin{align}
 \label{AO-GSO1}   (a^\dagger)^na^n=\sum_{k=0}^{n}\mathbbm{s}_f(n,k,H)(a^\dagger a)^k.
\end{align}
The properties and solutions of these operators are well studied in \cite{ouahhabi2024generalized,HABIB2026131948}. The Stirling operators of the second kind are expressed as complete  homogeneous symmetric polynomials of degree $n-k$ in terms of the quantum operator function of the second kind as follows:
 \begin{align}
 \label{gso2} \mathds{S}_f(n,k,H)   =\sum_{0\leq p_{n-k}\leq \cdots\leq p_1\leq k} \prod_{i=1}^{n-k} (p_i)_f(H).
 \end{align}
On other hand, those of the first kind are represented, up to sign,  as the elementary symmetric polynomials of the first $n-1$ quantum operator functions as follows:
\begin{align}
    \label{gso1}    \mathbbm{s}_f(n,k,H)=(-1)^{n-k}\sum_{1\leq p_1<p_2<\cdots < p_{n-k}\leq n-1}\prod_{i=1}^{n-k}(p_i)_f(H).
\end{align}
\\
This operator-valued generalization framework encompasses the standard case of the QHO as a special case.  By substituting \eqref{osc-qof} into \eqref{gso2} and \eqref{gso1}, one recovers the standard Stirling numbers of the second kind $ S(n,k)$ and first kind $s(n,k)$, respectively. Indeed, one obtains:
\begin{align}
\label{gso-ocs}        \mathds{S}_{f_{ho}}(n,k,H)&=\left[\sum_{0 \leq p_1 \leq p_2\leq\cdots \leq p_{n-k}\leq k} \prod_{i=1}^{n-k} p_i\right]\mathds{1}=S(n,k)\mathds{1},\\
    \label{gso1-ocs}    \mathbbm{s}_{f_{ho}}(n,k,H)&=\left[(-1)^{n-k}\sum_{1\leq p_1<p_2<\cdots < p_{n-k}\leq n-1}\prod_{i=1}^{n-k}p_i \right]\mathds{1} = s(n,k)\mathds{1},
\end{align}
respectively. For later comparison, the first values of the latter, for $ 1 \leq k,n \leq 5$ are listed in \autoref{tab:0} and \autoref{tab:1}.\\

\begin{table}[H]
\begin{center}
\begin{subtable}{0.45\textwidth}
\begin{center}
\begin{tabular}{c|cccccccc}\hline\hline
k\textbackslash{}n & 1 & 2 & 3 & 4 & 5      \\ \hline \hline 

1                  & 1 & 1 & 1 & 1 & 1      \\
2                  &   & 1 & 3 & 7 & 15 \\
3                  &   &   & 1 & 6 & 25  \\
4                  &   &   &   & 1 & 10  \\
5                  &   &   &   &   & 1   \\   \hline\hline
\end{tabular}
\caption{}
\label{tab:0}
\end{center}
\end{subtable}
\hfill
\begin{subtable}{0.45\textwidth}
\begin{center}
\begin{tabular}{c|cccccc}
\hline\hline
$k\backslash n$ & 1 & 2    & 3    & 4    & 5     \\
\hline\hline
1     & 1 & $-1$ & $2$  & $-6$ & $24$  \\
2     &   & 1    & $-3$ & $11$ & $-50$ \\
3     &   &      & 1    & $-6$ & $35$  \\
4     &   &      &      & 1    & $-10$ \\
5     &   &      &      &      & 1    \\ 
\hline\hline
\end{tabular}
\caption{}
\label{tab:1}
\end{center}
\end{subtable}
\end{center}
\caption{(a) The Stirling numbers of the second kind associated with the QHO, (b) The Stirling numbers of the first kind associated with QHO.}
\end{table}
\subsection{Generalized Whitney operators of the second kind} 
Let us assume that in the framework of the GHA, the normal-ordered expansion of powers of the following function of the generalized number operator:
\begin{align}
\label{NO-GWO2}  (s\,a^\dagger a +[1]_f(H))^n = \sum_{k=0}^{n}s^k\; \mathds{W}_f^s(n,k,H)(a^\dagger)^k a^k,  
\end{align}
where $s$ is a fixed parameter and  $\mathds{W}_f^s(n,k,H)$ is analytic functions depending on the Hamiltonian  $H$, referred to as the generalized Whitney operators of the second kind.  This definition leads to the following conditions:
\begin{align} \label{condition-GWO1}
    \begin{cases}
 \mathds{W}_f^s(n,k,H)&=0,\  \ \text{if} \ k> n \; or\; k<0 ,\\
 \mathds{W}_f^s(n,n,H)&=\mathds{1},\\
 \mathds{W}_f^s(n,0,H)&=\left([1]_f(H)\right)^n.
\end{cases}
\end{align}
Furthermore, from \eqref{ak-qof1} and \eqref{adk-qof}–\eqref{H-a-adager}, one can readily derive their commutation relations with arbitrary powers of the creation and annihilation operators, namely:
\begin{subequations}
\begin{align}
\label{66}a^m \mathds{W}_f^s(n,k,f^j(H)) &=\mathds{W}_f^s(n,k, f^{j+m}(H)) a^m,\\
\label{68}\mathds{W}_f^s(n,k,f^j(H)) (a^\dagger)^m &= (a^\dagger)^m \mathds{W}_f^s(n,k, f^{j+m}(H)), \\
\label{70}N_f \mathds{W}_f^s(n,k,H) &= \mathds{W}_f^s(n,k,H)N_f.
\end{align}
\end{subequations}
Hence, by induction, one can prove their recurrence relation as follows:
\begin{align}
\label{gwo-recurrence}    \mathds{W}_f^s(n+1,k,H)=\mathds{W}_f^s(n,k-1,H)+\left[s\,(k)_f(H)+ [1]_f(H)\right]\mathds{W}_f^s(n,k,H),
\end{align}
whose solution for $n>k$ may be written explicitly as follows:
\begin{align}
\label{gwo2nd-solution-}    \mathds{W}_f^s(n,k,H)=\sum_{0 \leq p_{n-k} \leq\cdots \leq p_{2}\leq p_{1}\leq k} \prod_{i=1}^{n-k} \left[ s\,(p_i)_f(H)+[1]_f(H)\right].
\end{align}
In particular,  for $k=1$ and $n-1$, we have:
\begin{align}
\label{gwo(n,1),H}    \mathds{W}_f^s(n,n-1,H) &= \sum_{j=0}^{n-1}\left[ s\,(j)_f(H)+[1]_f(H) \right],\\
        \mathds{W}_f^s(n,1,H) &= \sum_{j=1}^{n}\binom{n}{j} s^{j-1}\left[(1)_f(H)\right]^{j-1}\left[[1]_f(H)\right]^{n-j},
\end{align}
respectively.
Indeed, it is straightforward to see, the verification of this solution can be accomplished by a direct computation as follows \eqref{gwo-recurrence}:
\begin{align*}
    \mathds{W}_f^s(n+1,k,H) &= \sum_{0\leq p_{n+1-k}\leq p_{n-k}\leq \cdots\leq p_1\leq k} \prod_{i=1}^{n+1-k} \left[s\,(p_i)_f(H)+[1]_f(H)\right]\\
    &=\sum_{p_1=0}^{k-1}[s(p_1)_f(H)+[1]_f(H)]\sum_{0\leq p_{n+1-k}\leq p_{n-k}\leq \cdots\leq p_2\leq p_1} \prod_{i=2}^{n+1-k}\left[s (p_i)_f(H)+[1]_f(H)\right]\\ &+ \left[s\,(k)_f(H)+[1]_f(H)\right]\sum_{0\leq p_{n+1-k}\leq p_{n-k}\leq \cdots\leq p_2\leq p_1} \prod_{i=2}^{n+1-k} [s\,(p_i)_f(H)+[1]_f(H)]\\
&=\sum_{0\leq p_{n+1-k}\leq p_{n-k}\leq \cdots\leq p_1\leq k-1} \prod_{i=1}^{n-(k-1)} [s\,(p_i)_f(H)+[1]_f(H)]\\ &+ [s\,(k)_f(H)+[1]_f(H)]\sum_{0\leq p'_{n-k}\leq p'_{n-k-1}\leq \cdots\leq p'_1\leq k} \prod_{i=1}^{n-k} [s\,(p'_i)_f(H)+[1]_f(H)]\\
&\\
&=\mathds{W}_f^s(n,k-1,H)+[s\,(k)_f(H)+[1]_f(H)]\mathds{W}_f^s(n,k,H),
\end{align*}
where the last term of the third equality is obtained from the corresponding term of the second equality by the change $p_i\rightarrow p'_{i-1}$.\\
Note that to include the initial conditions in \eqref{condition-GWO1} into the general expression \eqref{gwo2nd-solution-}, it is convenient to extend the summation and the product for any $k$ such that $\prod_{i=1}^{n-k}(\cdots) = \mathds{1}$ for $k\ge n$, and $\sum_{\substack{0\leq p_{n-k} \leq \cdots \leq p_{1}\leq p_0=k}} (\cdots)=0$ for $k>n$.

Another way to solve the recurrence relation \eqref{gwo-recurrence} is to introduce the generalized operator valued generating function of $\mathds{W}_f^s(n,k,H)$ as follows:
\begin{align}
\label{gf-gwo2}    G_k(x,H)=\sum_{n=k}^{\infty} \mathds{W}_f^s(n,k,H)x^n.
\end{align}
This method is detailed by Blasiak in  \cite{blasiak2005combinatorics}. Using the recurrence relation \eqref{gwo-recurrence}, we obtain for $k\geq 1$:
\begin{align}
 \label{rc-rel-gf}   G_k(x,H)=\frac{x}{1-[s\,(k)_f(H)+[1]_f(H)]x}G_{k-1}(x,H),
\end{align}
with the initial condition given by:

\begin{align}
    G_0(x, H)  = \frac{1}{1-[1]_f(H)\,x}.
\end{align}
Consequently, by iteration, it follows:
\begin{align}
 \label{gwo-gf2-re}               G_k(x,H) &=x^k\prod_{j=0}^k\frac{1}{1-[s\,(j)_f(H)+[1]_f(H)]x},
\end{align}
or equivalently:
\begin{align}\label{gen-gunt-WO}
    G_k(x,H)=x^k\sum_{t=0}^{k}\frac{\beta_t}{1-[s\,(t)_f(H)+[1]_f(H)]x},
\end{align}
where,
\begin{equation}
 \beta_t=\frac{1}{\displaystyle \prod_{\substack{j=0 \\ j \neq t}}^{k} \left[ 1-\frac{s\, (j)_f(H)+[1]_f(H)}{s\, (t)_f(H)+[1]_f(H)}\right]}   \cdot
\end{equation}
Thus, comparing \eqref{gen-gunt-WO} with that given in \eqref{gf-gwo2}, leads  to the following rational solution:
\begin{align}
    \mathds{W}_f^s(n,k,H) = \sum_{t=0}^{k} \frac{[s\,(t)_f(H)+[1]_f(H)]^n}{\displaystyle\prod_{\substack{j=0 \\ j \neq t}}^{k}s[\,(t)_f(H)- \,(j)_f(H)]}\cdot
\end{align}
It is also possible to take the Taylor expansion of  \eqref{gwo-gf2-re} and then deduce that:
\begin{align}
\begin{split}
    G_k(x,H) &=\sum_{n=k}^{\infty}\left[\, \sum_{p_0+p_1+\cdots p_k=n-k} \prod _{j=0}^{k}[s\,(j)_f(H)+[1]_f(H)]^{p_j} \right]x^n,
    \end{split}
\end{align}
and comparing with the expression \eqref{gf-gwo2}, we obtain the following equivalent solution:
\begin{align}\label{comp-sym-gwo}
    \mathds{W}_f^s(n,k,H) = \sum_{p_0+p_1+\cdots+p_k=n-k}\prod_{j=0}^{k}\left[ s (j)_f(H) +[1]_f(H)\right]^{p_j},
\end{align}
as complete symmetric functions of degree $n-k$.

Now to recover the specific case of the QHO, one should insert the expression of the characteristic function given by \eqref{osc-cf}  into the general expression \eqref{gwo2nd-solution-}. This leads to: 
\begin{align}
  \label{gwo2-ocs} \mathds{W}_{f_{ho}}^{s}(n,k,H)= W_s(n,k)\mathds{1},
\end{align}
where $W_s(n,k)$ are the standard Whitney numbers of the second kind given explicitly by:
\begin{align}
\label{ocs-gwo2-1} W_s(n,k)= \sum_{0 \leq p_1 \leq p_2\leq\cdots \leq p_{n-k}\leq k} \prod_{i=1}^{n-k} \left[ s\,p_i+1\right],
\end{align}
which satisfies the well known recurrence relation, namely: 
\begin{align}\label{rec_wn-qho}
    W_s(n+1,k)=W_s(n,k-1)+[s\,k +1] W_s(n,k),
\end{align}
deduced here from its $f$-analogue in \eqref{gwo-recurrence} by setting $(k)_{f_{ho}}(H)=[k]_{f_{ho}}(H)=k\mathds{1}$ as expected for the QHO.\\
It is worth noting that in the present framework, as with the QHO, the operator nature of the Whitney numbers do not disappear, contrary to what is known in the literature; the Whitney numbers appear as factors of the identity operator and together constitute the Whitney operators. 

Finally, for later reference, let us list the first few values of Whitney numbers associated with the QHO, for $0\leq n,k\leq 5$, in the \autoref{tab:2}.
\begin{table}[H]
    \centering
    \begin{tabular}{l|lllllllll}
    \hline\hline
k $\backslash$ n & 0 & 1 & 2 & 3 & 4 & 5 \\
\hline\hline
0 & 1 & 1 &  1    &    1       &     1           &  1\\
1 & & 1 & $s+2$ & $s^2+3s+3$ & $s^3+4s^2+6s+4$ & $s^4+5s^3+10s^2+10s+5$ \\
2 & &  & 1 & $3s+3$ & $7s^2+12s+6$ & $15s^3+35s^2+30s+10$ \\
3 &  &  &  & 1 & $6s+4$ & $25s^2+30s+10$ \\
4 &  &  &  &  & 1 & $10s+5$ \\
5 & &  &  &  &  & 1\\
\hline\hline
    \end{tabular}
    \caption{The Whitney numbers of the second kind associated the QHO.}
    \label{tab:2}
\end{table}

\subsection{Generalized Whitney numbers of the second kind}
As the generalized Whitney operators of the second kind are functions of the Hamiltonian $H$, they are represented in the Fock space by diagonal matrices, whose diagonal elements are written as:
\begin{align}
    \braket{m|\mathds{W}_f^s(n,k,H)|m}\equiv \mathds{W}_f^s(n,k,\alpha_m),
\end{align}
which we call the generalized Whitney numbers of the second kind . For notational simplicity, we will hereafter write the numbers as $\mathds{W}_f^s(n,k,m)$ where $m$ stand for $\alpha_m$.\\
Furthermore, from the commutation relations \eqref{power-gha2} and \eqref{H-a-adager}, one obtains \cite{ouahhabi2024generalized} :
\begin{align}
 \label{H-faling}   (a^\dagger)^n a^n = \prod_{i=0}^{n-1}\left[ a^\dagger a -(i)_f(H) \right],
\end{align}
which gives rise in the Fock-space basis:
\begin{align}
\begin{split}
    \left[ \left[m\right]_f(\alpha_0)\right]_f^{\underline{k}}&= \prod_{i=0}^{k-1}\left( [m]_f(\alpha_0) -(i)_f(\alpha_m)\right)\\
& =\prod_{i=0}^{k-1}\left[m-i\right]_f(\alpha_0),\quad k\geq 1,
\end{split}
\end{align}
where $\left[ \left[ m\right]_f(\alpha_0) \right]_f^{\underline{k}}$ denotes the generalized falling factorial. 
This leads to writing \eqref{NO-GWO2} in the Fock space as:
\begin{align}
\label{f-faling-gwo}    \left( s\,\left[ m\right]_f(\alpha_0)+[1]_f(\alpha_m) \right)^n = \sum_{k=0}^{n} s^k\,\mathds{W}_f^s(n,k, m) \, \left[\left[ m\right]_f(\alpha_0)\right]_f^{\underline{k}}
\end{align}
As a polynomial has a finite set of zero, it is possible to justify the following generalization of \eqref{f-faling-gwo}:
\begin{align}\label{gen-cof-base}
    (\,sx+[1]_f(\alpha_m)\,)^n = \sum_{k=0}^{n} s^k \, \mathds{W}_f^s(n,k,m) \left[x\right]_f^{\underline{k}}
\end{align}
where $\left[x\right]_f^{\underline{k}}=\prod_{i=0}^{k-1}[x-(i)_f(\alpha_m)]$ with the convention $\left[x\right]_f^{\underline{0}}=1$. This implies that the generalized Whitney numbers are seen as connection coefficients between the generalized falling factorial and the polynomial basis of the form $   (\,sx+[1]_f(\alpha_m)\,)^n$.

Now, for the QHO case, the diagonal elements of the matrix representation of the generalized Whitney operators given by \eqref{gwo2-ocs}  reduces to the standard Whitney numbers, namely:
\begin{align}\label{wit-num-qho}
        \braket{m|\mathds{W}_{f_{ho}}^{s}(n,k,H)|m}= W_s(n,k).
\end{align}
Accordingly, \eqref{gen-cof-base} reduces to:
\begin{align}
    (sx+1)^n=\sum_{k=0}^ns^k\,W_s(n,k)x^{\underline{k}},
\end{align}
where $x^{\underline{k}}=x(x-1)\cdots (x-k+1)$ is the standard falling factorial. Hence, we recover the classical Whitney numbers interpreted as connection coefficients between the falling factorial basis and the polynomial basis of the form $(mx+1)^n$. 
\subsection{Connection with the generalized Stirling numbers}
As in the case of the standard Whitney numbers \cite{benoumhani1996whitney, shattuck2017identities}, we consider in this section the relationship between the generalized Whitney operators and the generalized Stirling operators, as well as the connection between the corresponding generalized numbers. From \eqref{AO-GSO1} and \eqref{NO-GWO2}, we obtain:
\begin{align}\label{Ws1}
    \left(s\, a^\dagger a+[1]_f(H)\right)^n = \sum_{l=0}^{n}\left[ \sum_{k=l}^{n} s^k \, \mathds{W}_f^s(n,k,H)\,\mathbbm{s}_f(k,l,H)\right] (a^\dagger a)^l.
\end{align}
On the other hand, we have :
\begin{equation}\label{binm-aa+}
  \left(s\, a^\dagger a+[1]_f(H)\right)^n =   \sum_{l=0}^{n} \binom{n}{l}\left[ [1]_f(H)\right]^{n-l} s^l (a^\dagger a)^l,
\end{equation}
where $\binom{n}{l}=\frac{n!}{l!(n-l)!}$ is the binomial coefficient.
Hence, by comparing the coefficients of $(a^\dagger a)^l$ in \eqref{Ws1} and \eqref{binm-aa+}, it follows:
\begin{align}
  \label{binomial}  \binom{n}{l}= \left[\sum_{k=l}^{n} s^{k-l} \, \mathds{W}_f^s(n,k,H)\,\mathbbm{s}_f(k,l,H) \right].\left( [1]_f(H)\right)^{l-n}.
\end{align}
Similarly, substituting \eqref{GSO2} in \eqref{binm-aa+}, we obtain:
\begin{align}\label{WS2}
      \left(s\, a^\dagger a+[1]_f(H)\right)^n = \sum_{k=0}^{n}\left[\sum_{ l=k}^{n} \binom{n}{l}\, \left[ [1]_f(H)\right]^{n-l} \, s^l\, \mathds{S}_f(l,k,H) \right](a^\dagger)^ka^k.
\end{align}
Hence, comparing the coefficients of $(a^\dagger)^k a^k$ in \eqref{WS2} and in \eqref{NO-GWO2}, we obtain:
\begin{align}
\label{gwo-gso}    \mathds{W}_f^s(n,k,H)=\sum_{ l=k}^{n} \binom{n}{l}s^{l-k} \, \mathds{S}_f(l,k,H) \, \left[ [1]_f(H)\right]^{n-l} .
\end{align}
Furthermore, using \eqref{GSO2} and \eqref{GHA3} we have: 
\begin{align}
\begin{split}
(a^\dagger a)^{n+1} &= a^\dagger \left( a^\dagger a +[1]_f(H) \right)^n a,\\ 
\label{ident2}&=\sum_{k=0}^{n+1}\left[ \sum_{l=k-1}^{n}\binom{n}{l} \mathds{S}_f\left(l,k-1,f^{-1}(H)\right)\left[[1]_f(f^{-1}(H))\right]^{n-l}\right] (a^\dagger)^k a^k.
\end{split}
\end{align}
Hence, comparing \eqref{GSO2} with \eqref{ident2}, we derive the recurrence formula for the generalized Stirling operators of the second kind as follows:
\begin{align}
  \label{recu-gso2}  \mathds{S}_f(n+1,k+1,H) &= \sum_{l=k}^{n}\binom{n}{l} \mathds{S}_f\left(l,k,f^{-1}(H)\right)\, \left[[1]_f(f^{-1}(H))\right]^{n-l}.
\end{align}
Comparing the latter with \eqref{gwo-gso} in the case $s=1$ gives:
\begin{align}
  \label{recu-gso23}  \mathds{W}_f^{1}(n,k,f^{-1}(H)) = \mathds{S}_f(n+1,k+1,H),
\end{align}
or equivalently:
\begin{align}
  \label{recu-gso3}   \mathds{W}_f^{1}(n,k,{H}). = \mathds{S}_f(n+1,k+1,f(H)).
\end{align}    
In the Fock state basis, the operator relations \eqref{binomial}, \eqref{gwo-gso} and \eqref{recu-gso2} reduce to relations between generalized Whitney numbers and generalized Stirling numbers as follows:
\begin{align}
  \label{binomial-gws1}  \binom{n}{l}\delta_{m,m'}&= \left[\sum_{k=l}^{n} s^{k-l} \, \mathds{W}_{f}^s(n,k,m)\,\mathbbm{s}_{f}(k,l,m')\right]\left[ [1]_{f}(f^{m'}(\alpha_0))\right]^{l-n},\\
      \label{gwn-gsn2}    \mathds{W}_f^s(n,k,m)&=\sum_{ j=k}^{n} \binom{n}{j}s^{j-k} \mathds{S}_f(j,k,m)  \, \left[ [1]_f(f^m(\alpha_0))\right]^{n-j} ,\\
      \label{recu-gsn4}   \mathds{W}_f^{1}(n,k,m) &= \mathds{S}_{f}(n+1,k+1,m+1).
\end{align}
respectively.
Note that the corresponding relations associated with the QHO are deduced by taking these generalized operators as specified in \eqref{gso-ocs}, \eqref{gso1-ocs} and \eqref{gwo2-ocs}. In this case we obtain the known relations connecting the Whitney and Stirling numbers, say:
 \begin{align}
      \label{binomial-qho}  \binom{n}{l}&= \sum_{k=l}^{n} s^{k-l} \, {W}_s(n,k)\,{s}(k,l),\\
   \label{mwn-ocs-3} W_s(n,k) &= \sum_{ l=k}^{n} \binom{n}{j}\,s^{j-k} \,{S}(l,k),\\
   W_1(n,k) &=S(n+1, k+1) = \sum_{l=k}^{n}\binom{n}{l}S(l,k).   
\end{align}
respectively.
\section{Application to systems beyond the QHO}
\subsection{Q-deformed quantum harmonic oscillator}
The q-deformation of the quantum harmonic oscillator (q-QHO) has been widely studied in the literature \cite{arik1976hilbert, biedenharn1989quantum, macfarlane1989q} owing to its fundamental importance in the theory of deformed algebras and its numerous applications in modern quantum physics  (see for example, \cite{bonatsos1995quantum, bonatsos1999quantum}). Within the present framework of generalization, the associated q-deformed Heisenberg algebra is defined by the characteristic function given by:
\begin{align}
 \label{q-cf}   f_q(H)= q^2H+1,
\end{align}
which reduces to the standard case described by \eqref{osc-cf} when $q \rightarrow 1$. The inverse of this characteristic function is given by:
\begin{align}
\label{q-inver-cf}    f_q^{-1}(H) = q^{-2}H+q^{-2}.
\end{align}
Hence,  the kth iterates of both \eqref{q-cf} and \eqref{q-inver-cf} is given in compact form as follows:
\begin{align}
    f_q^{\pm k}(H)=q^{\pm 2k} H+[\pm k]_{q^2},
\end{align}
thereby, the quantum operator functions of both kinds given by \eqref{qof-1st-kind} and \eqref{qof-2nd-kind} read:
\begin{align}
 \label{q-qof-1nd-kind}   [k]_{f_q}(H)&=[k]_{q^2}[1]_{f_q}(H)\\
 \label{q-qof-2nd-kind}   (k)_{f_q}(H)&=q^{-2k}[k]_{q^2}[1]_{f_q}(H)
\end{align}
where $[k]_{\mu} = (1-\mu^{k})/(1-\mu)$ are the so called $\mu$-integers.  With this at hand, all the established results in Section $3$ for a general GHA, can be translated concretely in terms of the deformation parameter $q$ and the Hamiltonian of the associated system or its energy spectrum. 

First, upon substituting \eqref{q-qof-2nd-kind} into \eqref{gwo-recurrence} and \eqref{gwo2nd-solution-}, the q-deformed recurrence relation reads:
\begin{align}
\label{q-gwo-recurrence}    \mathds{W}_{f_q}^{s}(n+1,k,H) &=\mathds{W}_{f_q}^{s}(n,k-1,H)+\left(s\,q^{-2}\,[k]_{q^{-2}}+1\right)[1]_{f_q}(H)\,\mathds{W}_{f_q}^{s}(n,k,H),
\end{align}
and its corresponding solution reads:
\begin{align}
\label{q-gwo-solution} \mathds{W}_{f_q}^{s}(n,k,H) &= W_{q^{-2}}^{s'}(n,k) [1]_{f_q}(H)^{n-k}, \quad s'=sq^{-2},
\end{align}
respectively, where:
\begin{align}
\label{q-gwo} W_{q^{-2}}^{s'}(n,k) &=   \sum_{0 \leq  p_{n-k} \leq\cdots \leq p_1\leq k} \prod_{i=1}^{n-k} \left( s'\,[p_i]_{q^{-2}}+1\right),
\end{align}
are the q-deformed Whitney numbers of the second kind.
It should be noted that, conversely, by substituting \eqref{q-gwo-solution} into \eqref{q-gwo-recurrence}, we obtain the recurrence relation of the q-deformed Whitney numbers of the second kind as follows:
 \begin{align}
 \label{q-rec-s'}    W_{q^{-2}}^{s'}(n+1,k) &= W_{q^{-2}}^{s'}(n,k-1) + [s'[k]_{q^{-2}}+1]W_{q^{-2}}^{s'}(n,k),
 \end{align}
which can be identified with the one obtained in  \cite{mangontarum2015q} by applying the transformation  $W_q^s(n,k)=q^{k(k-1)/2}\widetilde{W}_q^s(n,k)$ and the identification  $q\rightarrow q^{-2}$.
To see what the expression \eqref{q-gwo-solution} yields explicitly, let us list below its first few values in terms of the parameter $q$, for $1\leq k,n\leq 4$:
\begin{flalign}\label{explicit-qH}
&\begin{aligned}
\mathds{W}_{f_q}^{s}(2,1,H)
&=q^{-2}(2 q^2+s) [(q^2-1) H+1]
,\\
\mathds{W}_{f_q}^{s}(3,1,H)
&= q^{-4}(3 q^4+3 q^2 s+s^2) [(q^2-1) H+1]^2
,\\
\mathds{W}_{f_q}^{s}(3,2,H)
&= q^{-4} (3 q^4+s+2 q^2 s) [(q^2-1) H+1]
,\\
\mathds{W}_{f_q}^{s}(4,1,H)
&= q^{-6}(4 q^6+6 q^4 s+4 q^2 s^2+s^3) [(q^2-1) H+1]^3
,\\
\mathds{W}_{f_q}^{s}(4,2, H)
&= q^{-8}\,(6 q^8+8 q^6 s+s^2+3 q^2 s^2+q^4 s (4+3 s))\, [(q^2-1) H+1]^2
,\\
\mathds{W}_{f_q}^{s}(4,3, H)
&= q^{-6}\,(4 q^6+s+2 q^2 s+3 q^4 s)\, [(q^2-1) H+1],
\end{aligned}&
\end{flalign}
where $[1]_{f_q}(H)=(q^2-1)H+1$.\\
Now, in the Fock space, it is not difficult to deduce from 
\eqref{Hamiltonian}, \eqref{actN-gha}, \eqref{generalized-Hamil} and \eqref{q-qof-2nd-kind} that  the energy spectrum of the q-QHO can be readily expressed as follows:
\begin{align}\label{spectrqQGHO1}
    \alpha_m = q^{2m} \alpha_0(q) +[m]_{q^2},
\end{align}
where $\alpha_0 \equiv \alpha_0(q)$ is the ground-state energy level depending on the deformation parameter $q$ such as $\alpha_0(q=1)=1/2$. We take it as in \cite{habib2027} as follows:
\begin{align}\label{spectr-qHOS2}
    \alpha_0(q) = \frac{1}{[2]_q}.
\end{align}
This allows to write \eqref{spectrqQGHO1} as: 
\begin{align}\label{spectrqQGHO1}
    \alpha_m (q) = \left[m+\frac{1}{2}\right]_{q^2}=\frac{[2m+1]_q}{[2]_q},
\end{align}
which clearly reduces to the energy spectrum of the QHO given by  \eqref{spectQHO} when $q\to 1$.
In this case, the diagonal elements of the unit quantum operator function of the first kind read:
\begin{align}\label{unit-qQHO}
    \braket{m|[1]_{f_q}(H)|m} =[1]_{f_{q}}(\alpha_m)=q^{2m+1}.
\end{align}
Consequently, from \eqref{q-gwo-recurrence},  we obtain the recurrence relation for the corresponding generalized Whitney numbers as follows:
\begin{align}
\mathds{W}_{f_q}^s(n+1,k,m) &= \mathds{W}_{f_q}(n,k-1,m) + q^{2m+1}\left[ s\, q^{-2}\, [k]_{q^{-2}} +1 \right] \mathds{W}_{f_q}^s(n,k,m).
\end{align}
and so, from \eqref{q-gwo-solution} and \eqref{q-gwo}, the solution:
\begin{align}
    \mathds{W}_{f_q}^{s}(n,k,m) &= \left[\sum_{0 \leq  p_{n-k}\leq\cdots \leq p_2\leq p_{1}\leq k} \prod_{i=1}^{n-k}\left[ s\, q^{-2}[p_i]_{q^{-2}} + 1 \right]\right]q^{(2m+1)(n-k)}.
\end{align}
To establish the connection with the q-deformed Stirling numbers, let us briefly recall the main results concerning the latter as obtained in \cite{ouahhabi2024generalized} and \cite{HABIB2026131948}, but with the ground state in \eqref{spectr-qHOS2} instead of  $\alpha_0=1/2$. The q-deformed Stirling operators of the second kind and their corresponding q-deformed Stirling numbers are given by \cite{ouahhabi2024generalized}:  
\begin{align}
    \label{gsoqdef} \mathds{S}_{f_q}(n,k,H) & = q^{2(k-n)}S_{q^{-2}}(n,k)\left[ [1]_{f_q}(H)\right]^{n-k},\\
\label{gsoqdef1} \mathds{S}_{f_q}(n,k, m) &= S_{q^{-2}}(n,k)q^{(2m-1)(n-k)}, 
\end{align}
respectively, where $S_{q^{-2}}(n,k)$ denotes the q-deformed Stirling numbers of the second kind, with the explicit expression as follows \cite{katriel1992normal, katriel1995ordering, katriel1998stirling,schork2003combinatorics, ernst2008q}:
\begin{align}
S_{q^{-2}}(n,k) &=\sum_{1\leq p_{n-k}\leq \cdots\leq p_1\leq k} \prod_{i=1}^{n-k} \left[ p_i \right]_{q^{-2}}.
  \end{align} 
Similarly, the q-deformed Stirling operators of the first kind and their corresponding q-deformed numbers are  obtained as follows \cite{habib2027}:
\begin{align}
    \label{gso1-qdef} \mathbbm{s}_{f_q}(n,k,H) & = q^{2(k-n)}\mathbbm{s}_{q^{-2}}(n,k)\left[ [1]_{f_q}(H)\right]^{n-k},\\
\label{gsn1-qdef1} \mathbbm{s}_{f_q}(n,k, m) &= \mathbbm{s}_{q^{-2}}(n,k)q^{(2m-1)(n-k)}, 
\end{align}
respectively, where $\mathbbm{s}_{q^{-2}}(n,k)$ denotes the q-deformed Stirling numbers of the first kind considered in the literature, whose expression is given by \cite{mansour2016commutation}:
\begin{align}
\mathbbm{s}_{q^{-2}}(n,k) &=\sum_{1\leq p_1<p_2\cdots <p_{n-k}< n-1} \prod_{i=1}^{n-k} \left[ p_i \right]_{q^{-2}}.
  \end{align} 
So, upon substituting \eqref{gsoqdef} into  \eqref{gwo-gso}, the generalized q-deformed Whitney operators are written in terms of the q-deformed generalized Stirling operators as:
\begin{align}
\begin{split}
\label{q-gwo-gso}    \mathds{W}_{f_q}^s(n,k,H)&= \sum_{ j=k}^{n} \binom{n}{j} s^{j-k} \mathds{S}_{f_q}(j,k,H)[1]_{f_q}(H)^{n-j},\\
&= \left[\sum_{ j=k}^{n} \binom{n}{j} [sq^{-2}]^{j-k}S_{q^{-2}}(j,k)\right] \left[[1]_{f_q}(H)\right]^{n-k}.
\end{split}
\end{align}
Consequently, in the Fock state basis,  the q-deformed generalized Whitney numbers of the second kind are expressed in terms of the q-deformed generalized Stirling numbers of the second kind as follows:
\begin{align}
\begin{split}
    \mathds{W}_{f_q}^{s}(n,k,m) &=\sum_{j=k}^{n}\binom{n}{j} s^{j-k}  \mathds{S}_{f_{q}}(j,k,m)\,q^{(2m+1)(n-j)} \\
    &=\left[\sum_{j=k}^{n}\binom{n}{j} \left[ sq^{-2}\right]^{j-k}  S_{q^{-2}}(j,k)\right]\,q^{(2m+1)(n-k)}.
    \end{split}
\end{align}
From which we deduce the relation between the q-deformed Whitney numbers and the q-deformed Stirling numbers \cite{mangontarum2015q}:
\begin{align}
    W_{q^{-2}}^s(n,k) =\sum_{j=k}^{n}\binom{n}{j} [{sq^{-2}}]^{j-k}  S_{q^{-2}}(j,k).
\end{align}
Finally, the matrix representation of the q-deformed Whitney operators are explicitly:
\begin{align}
        \mathds{W}_{f_q}^{s}(n,k,H) &= W_{q^{-2}}^{s}(n,k)\begin{pmatrix}
q^{n-k} & 0 & 0 & 0 & \cdots  \\
0 & q^{3(n-k)} & 0 & 0 & \cdots\\
0 & 0 & q^{5(n-k)} & 0 & \cdots \\
\vdots & \vdots & \vdots & \vdots & \ddots  
\end{pmatrix}.
\end{align}

To compare with the standard Whitney numbers in \autoref{tab:2} corresponding to $q=1$, the first few values of these q-deformed generalized numbers, for $0 \leq n,k\leq 4$, are reported in the \autoref{tab:3}.

 \begin{table}[H]
\centering
\resizebox{1\textwidth}{!}{
\begin{tabular}{llllll}\hline\hline
$k\backslash n$ & 0  & 1 & 2 & 3 & 4 \\ 
\hline \hline \\ [1pt]
$0$ &1  & $q^{1+2m}$ & $q^{2+4m}$ & $q^{3+6m}$ & $q^{4+8m}$  \\[4pt]

$1$ &  & $1$ &
$q^{2m-1}(2q^2+s)$ &
$q^{4m-2}(3q^4+3q^2s+s^2)$ &
$q^{6m-3}(4q^6+6q^4s+4q^2s^2+s^3)$ \\[4pt]

$2$ &  &  & $1$ &
$q^{2m-3} (3 q^4 + s + 2 q^2 s)$ &
$q^{4m-6}(6 q^8 + 8 q^6 s + s^2 + 3 q^2 s^2 + q^4 s (4 + 3 s))$ \\[4pt]

$3$ &  &  &  & $1$ &
$q^{2m-5} (4 q^6 + s + 2 q^2 s + 3 q^4 s)$ \\[4pt]

$4$ &  &  &  &  & $1$ \\[4pt] \hline\hline
\end{tabular}}
\caption{The q-deformed generalized Whitney numbers $\mathds{W}_{f_q}^{s}(n,k,m)$ associated with q-QHO.}
\label{tab:3}
\end{table}
Likewise, upon substituting  \eqref{gso1-qdef} and \eqref{q-gwo-solution} into \eqref{binomial}, we obtain:
\begin{align}
  \label{binomial-qdefo}  \binom{n}{l}
  &= \sum_{k=l}^{n} s'^{k-l}  \, W_{q^{-2}}^{s'}(n,k
  )\, \mathbbm{s}_{q^{-2}}(k,l),
\end{align}
or more generally:
\begin{align}
  \label{bin-qdef-Foc}  \binom{n}{l}\delta_{m',m}&= \sum_{k=l}^{n}s'^{(k-l)}  \, W_{q^{-2}}^{s'}(n,k)\, \mathbbm{s}_{q^{-2}}(k,l) \, q^{2(m-m')(n-k)}.
\end{align}

\subsection{The infinite square-well potential}

The infinite square well potential (ISW) is one of the  fundamental models and widely studied in quantum physics (see for example \cite{belloni2014infinite} and references therein). The  dimensionless energy spectrum obtained  from the Schrödinger equation under the Dirichlet boundary conditions, is given by:
\begin{align}\label{spect-isw}
    \alpha_m = (m+1)^2,
\end{align}
where $m=0,1,2\cdots$ and so the ground state energy level is $\alpha_0=1$. The corresponding GHA is well studied in \cite{curado2008generalized}. Its associated characteristic function is given by:  
\begin{align}
  \label{f-swp}  f(H) = \left( \sqrt{H}+1\right)^2,
\end{align}
whose inverse is given by:
\begin{align}
    \label{f-inver-swp} f^{-1}_{isw}(H)=\left(\sqrt{H}-1\right)^2.
\end{align}
The kth iterates of both functions  can be readily computed and expressed in the following compact form:
\begin{align}
    f^{\pm k}_{isw}(H) = \left( \sqrt{H}\pm k\right)^2.
\end{align}
Accordingly, the quantum operator functions of the first and second kinds are obtained as \cite{ouahhabi2024generalized}:
\begin{align}
\label{swp-of-1st} [k]_{f_{isw}}(H) &= k\left( 2\sqrt{H}+k\right),\\
  \label{swp-of-2nd}  (k)_{f_{isw}}(H) &= k\left( 2\sqrt{H}-k\right),
\end{align}
respectively. Thus, substituting \eqref{swp-of-2nd} into \eqref{gwo-recurrence}, the recurrence relation for the generalized Whitney operators of the second kind associated with the ISW read:
\begin{align}
\label{swp-gwo-recurrence}    \mathds{W}_{f_{isw}}^{s}(n+1,k,H) &=\mathds{W}_{f_{isw}}^{s}(n,k-1,H)+\left[2\sqrt{H}\left( sk+1\right)-sk^2+1\right]\mathds{W}_{f_{isw}}^{s}(n,k,H),
\end{align}
and the corresponding the solution is explicitly as follows: 
\begin{align}
  \label{swpgwo-solution}  \mathds{W}_{f_{isw}}^{s}(n,k,H) &=\sum_{0 \leq p_1 \leq p_2\leq\cdots \leq p_{n-k}\leq k} \prod_{i=1}^{n-k} \left[2\sqrt{H}\left( s\, p_i+1\right)-s\,p_i^2+1\right].
\end{align}
To illustrate the latter expression, the first few explicit expressions for $1\leq k,n\leq 5$, are listed below:
\begin{flalign}\label{explicit-sH}
&\begin{aligned}
\mathds{W}_{f_{isw}}^s(2,1,H)&=  \sqrt{H} (2 s+4)-s+2,\\[4pt]
\mathds{W}_{f_{isw}}^s(3,1,H) &=H \left(4 s^2+12 s+12\right)+\sqrt{H} \left(12-4 s^2\right)+s^2-3 s+3,\\[4pt]
\mathds{W}_{f_{isw}}^s(3,2,H) &= \sqrt{H} (6 s+6)-5 s+3,\\[4pt]
\mathds{W}_{f_{isw}}^s(4,1,H)&=H^{3/2} \left(8 s^3+32 s^2+48 s+32\right)+H \left(-12 s^3-16 s^2+24 s+48\right)\\&+\sqrt{H} \left(6 s^3-8 s^2-12 s+24\right)-s^3+4 s^2-6 s+4,\\[4pt]
\mathds{W}_{f_{isw}}^s(4,2,H)&=H \left(28 s^2+48 s+24\right)+\sqrt{H} \left(-48 s^2-16 s+24\right)+21 s^2-20 s+6,\\[4pt]
\mathds{W}_{f_{isw}}^s(4,3, H)&=\sqrt{H} (12 s+8)-14 s+4.\\
\end{aligned}&
\end{flalign}
\\
In the Fock space representation  \eqref{swp-gwo-recurrence} and \eqref{swpgwo-solution} give the corresponding recurrence relation for the generalized Whitney numbers of the second kind and their explicit solution as follows:
\begin{align}
\label{swp-gwn-recurrence}    \mathds{W}_{f_{isw}}^{s}(n+1,k,m) &=\mathds{W}_{f_{isw}}^{s}(n,k-1,m)+ \left[2(m+1)\left( sk+1\right)-sk^2+1\right]\mathds{W}_{f_{isw}}^{s}(n,k,m),\\
  \label{swp-gwn-solution}  \mathds{W}_{f_{isw}}^{s}(n,k,m) &=\sum_{0 \leq p_1 \leq p_2\leq\cdots \leq p_{n-k}\leq k} \prod_{i=1}^{n-k} \left[2(m+1)\left( s\, p_i+1\right)-s\, p_i^2+1\right],
\end{align}
respectively.

Now, let us look at the explicit relationship with the generalized Stirling numbers of the first and second kinds. The latter are in this case as follows \cite{ouahhabi2024generalized, ouahhabi2025generalized}:
\begin{align}
\label{swp-gso2-recurrence }\mathds{S}_{f_{isw}}(n, k, H)&=\sum_{0\leq p_{n-k}\leq \cdots\leq p_1\leq k} \prod_{i=1}^{n-k} p_i(2\sqrt{H}-p_i),\\
\label{fswp-gso1}   \mathbbm{s}_{f_{isw}}(n,k,H) &=(-1)^{n-k}\sum_{1\leq p_1<p_2<\cdots <p_{n-k}\leq n-1}\prod_{i=1}^{n-k} p_i\left(2\sqrt{H}-p_i\right),
\end{align}
respectively; and their corresponding generalized  numbers
\begin{align}
 \label{swp-gsn2-solution}     \mathds{S}_{f_{isw}}(n, k, m)&=\sum_{0\leq p_{n-k}\leq \cdots\leq p_1\leq k} \prod_{i=1}^{n-k} p_i(2(m+1)-p_i),\\
 \label{expr-swp-gstirf}
    \mathbbm{s}_{f_{isw}}(n,k, m)&=(-1)^{n-k}\sum_{1\leq p_1<p_2<\cdots < p_{n-k} \leq n-1}\prod_{i=1}^{n-k} p_i(2(m+1)-p_i),
\end{align}
respectively. So, substituting \eqref{swp-of-1st} into \eqref{gwo-gso} and\eqref{binomial}, we get:
\begin{align}
\label{swp-gwo-gso}    \mathds{W}_{f_{isw}}^{s}(n,k,H)&=\sum_{ j=k}^{n} \binom{n}{j}\, s \,^{j-k} \mathds{S}_{f_{isw}}(j,k,H)[2\sqrt{H}+1]^{n-j},\\
\label{gwo-gso1-isw}\binom{n}{l}&=\sum_{k=l}^{n} s^{k-l} \, \mathds{W}_{f_{isw}}^s(n,k,H)\,\mathbbm{s}_{f_{isw}}(k,l,H)[2\sqrt{H}+1]^{l-n}.
\end{align}
In the Fock space representation, the latter operator relations give the corresponding numbers relations, namely: 
\begin{align}
\label{swp-gwn-gsn1}    \mathds{W}_{f_{isw}}^{s}(n,k,m)&=\sum_{ j=k}^{n} \binom{n}{j}\, s \,^{j-k} \mathds{S}_{f_{isw}}(j,k,m)[3+2m]^{n-j},\\
\label{gwn-gsn1}\binom{n}{l}\delta_{m,m'}&=\left[\sum_{k=l}^{n} s^{k-l} \, \mathds{W}_{f_{isw}}^s(n,k,m)\,\mathbbm{s}_{f_{isw}}(k,l,m')\right][3+2m']^{l-n},
\end{align}
where $\mathds{S}_{f_{isw}}(j,k,m)$ and $\mathbbm{s}_{f_{isw}}(k,l,m')$ are given by \eqref{swp-gsn2-solution} and \eqref{expr-swp-gstirf}, respectively.

Finally, it is instructive to explicitly calculate the first few values of the $\mathds{W}_{f_{isw}}^{s}(n,k,m)$. For this purpose, we can use \eqref{swp-gsn2-solution}  or alternatively  \eqref{gen-cof-base}, which in this case  reads as follows:
\begin{align}\label{swp-cof-bas}
    (s\,x+2m+3)^n = \sum_{k=0}^{n}s^k\, \mathds{W}_{f_{isw}}^{s}(n,k,m)\prod_{i=0}^{k-1}\left[ x- i(2m+2-i)\right],
\end{align}
which is computationally practical. These first values for $0\leq k,n \leq 4$ and fixed $m$ are listed in  \autoref{tab:4} below.

\begin{table}[H]
\centering
\resizebox{1\textwidth}{!}{
\begin{tabular}{l|lllll} \hline\hline
$k\backslash n$ & 0 & 1 & 2 & 3  \\ [4pt]
\hline\hline
0 & 1 & $2m+3$ & $(2m+3)^2$ & $(2m+3)^3$ \\ [4pt]
1 &  & 1 &
$2m(s+2)+s+6$ &
$4m^2(s^2+3s+3)+4m(s+3)^2+s^2+9s+27$ \\[4pt]
2 &  &  & 1 &
$6m(s+1)+s+9$ \\[4pt]
3 &  &  &  & 1 \\ \hline\hline
\end{tabular}
}
\caption{The generalized Whitney numbers $\mathds{W}_{f_{isw}}^{s}(n,k,m)$ associated with ISW.}
\label{tab:4}
\end{table}
Note that each element of the above \autoref{tab:4} is in fact a general diagonal element  $\mathds{W}_{f_{isw}}^{s}(n,k,H)$ for fixed $(n,k)$, whose first values for $ 1 \leq k<n \leq 3$ and $1\leq m\leq 3$ are listed below:\\[8pt]
$\mathds{W}_{f_{isw}}^s(2,1,H) = \textbf{diag}\{s+6, 3 s+10, 5 s+14, 7 s+18, 9 s+22, 11 s+26, \cdots\}$ \\[8pt]
$\mathds{W}_{f_{isw}}^s(3,1,H) = \textbf{diag}\{ s^2+9 s+27, 9 s^2+45 s+75, 25 s^2+105 s+147, 49 s^2+189 s+243, 81 s^2+297 s+363, 121 s^2+429 s+507, \cdots \}$ \\[8pt]
$\mathds{W}_{f_{isw}}^s(3,2,H) = \textbf{diag}\{s+9, 7 s+15, 13 s+21, 19 s+27, 25 s+33, 31 s+39, \cdots \}$\\

Lastly, it is interesting to note that the generalized Whitney numbers obtained in this work can be identified with several sequences published in the OEIS  by fixing the values of the parameters $s, m$ and $k$. Some of these identification are listed for $s=1,2$ below:
\begin{table}[H]
\begin{center}
\begin{tabular}{ |c|c|c|c|c|c| }
 \hline
$s$ & $m$ & $k$ & $n\geq$ & $\mathds{W}_{f_{isw}}^s(n,k,m)$ & OEIS \\ 
\hline
 \multirow{13}{*}{$1$} & -1 & 2 & $ 1$  &$ 0, 1, -2, 7, -20, 61, -182, 547, -1640,  \cdots$ &  \href{https://oeis.org/A014983/list}{A014983}\\
\cline{2-5} 
& $-1/2$ & $0$ &   $ 0$  & $1, 2, 4, 8, 16, 32, 64, 128, 256, \cdots $ & \href{https://oeis.org/A000079/list}{A000079} \\
\cline{3-5} 
&  & $1$ &   $ 0$  & $0, 1, 4, 12, 32, 80, 192, 448, 1024, \cdots $ & \href{https://oeis.org/A001787/list}{A001787} \\
\cline{3-5} 
&  & $3$ &   $2$  & $0, 1, 6, 24, 80, 240, 672, 1792, 4608, \cdots $ & \href{https://oeis.org/A001788/list}{A001788} \\
\cline{3-5} 
&  & $4$ &   $4$  & $1, 8, 40, 160, 560, 1792, 5376, 15360, 42240,  \cdots $ & \href{https://oeis.org/A001789/list}{A001789} \\
\cline{3-5} 
&  & $5$ &   $5$  & $1, 10, 60, 280, 1120, 4032, 13440, 42240, 126720,  \cdots $ & \href{https://oeis.org/A003472/list}{A003472} \\

\cline{2-6}
 & 0 & 0 &   $ 0$& $ 1, 3, 9, 27, 81, 243, 729, 2187, 6561, \cdots$ & \href{https://oeis.org/A000244/list}{A000244} \\
 \cline{3-6}
 &  & 1 &   $ 0$& $ 0, 1, 7, 37, 175, 781, 3367, 14197, 58975,\cdots$ & \href{https://oeis.org/A005061/list}{A005061} \\
 \cline{3-6}
 &  & 2 &   $ 0$& $0, 0, 1, 10, 67, 376, 1909, 9094, 41479, \cdots$ & \href{https://oeis.org/A086443/list}{A086443} \\
 \cline{3-6}
 &  & 3 &   $ 3$& $1, 14, 123, 868, 5381, 30618, 163951, 839216, 4149561, \cdots$ & \href{https://oeis.org/A394483/list}{A394483} \\
\cline{2-6}
 &$1/2$ & 0 &  $0$ & $1, 4, 16, 64, 256, 1024, 4096, 16384, 65536, \cdots$ & \href{https://oeis.org/A000302/list}{A000302}\\ \cline{3-6}
& & 1 &  $1$  & $1, 10, 76, 520, 3376, 21280, 131776, 807040, \cdots $ & \href{https://oeis.org/A016149/list}{A016149}\\ 
\cline{2-6}
&$1$ & 0 &  $0$ & $1, 5, 25, 125, 625, 3125, 15625, 78125, 390625, \cdots$ & \href{https://oeis.org/A000351/list}{A000351}\\
\cline{3-6}
& & 1 &  $1$ & $1, 13, 129, 1157, 9881, 82173, 673009, 5462197, \cdots $ & \href{https://oeis.org/A016162/list}{A016162}\\
\cline{3-6}
& & 2 &  $2$ & $1, 22, 327, 4100, 46781, 503202, 5201827, \cdots $ & \href{https://oeis.org/A020343/list}{A020343}\\
\cline{2-6}
& $3/2$ & 0  & $ 0$  & $1, 6, 36, 216, 1296, 7776, 46656, 279936, 1679616, \cdots$ & \href{https://oeis.org/A000400/list}{A000400}\\
\cline{3-6}
& & $1$ & $1$ & $1, 16, 196, 2176, 23056, 238336, 2430016, 24580096, \cdots$ & \href{https://oeis.org/A016173/list}{A016173}\\
\cline{3-6}
& & $2$ & $2$ & $1, 28, 532, 8560, 125776, 1747648, 23401792, \cdots$ & \href{https://oeis.org/A020758/list}{A020758}\\
\cline{2-6}
&$2$ & 0 &  $ 0$ & $1, 7, 49, 343, 2401, 16807, 117649, 823543, 5764801, \cdots $ & \href{https://oeis.org/A000420/list}{A000420}\\ 
\cline{3-6}
& & 1 &  $ 1$ & $1, 19, 277, 3667, 46405, 573667, 7001653, 84843379, \cdots $ & \href{https://oeis.org/A016184/list}{A016184}\\
\cline{2-6}
&$3$ & 0 &  $ 0$ & $1, 9, 81, 729, 6561, 59049, 531441, 4782969, 43046721,  \cdots$ & \href{https://oeis.org/A001019/list}{A001019}\\
\hline
\multirow{8}{*}{2}
& -1 & 2 &  $ 2$ & $1, 7, 50, 350, 2451, 17157, 120100, 840700, 5884901, \cdots$ & \href{https://oeis.org/A03311/list}{A033117}\\
\cline{3-6}
& & 3 &  $2$  & $0, 1, 8, 58, 408, 2859, 20016, 140116, 980816, \cdots$ & \href{https://oeis.org/A178730/list}{A178730}\\
\cline{2-6}
&$-1/2$ & $2$ &  $2$  & $1, 2, 8, 16, 48, 96, 256, 512, 1280, \cdots$ & \href{https://oeis.org/A001020/list}{A001020}\\
\cline{2-6}
&$0$ & 1 &  $0$  & $0, 1, 8, 49, 272, 1441, 7448, 37969, 192032, \cdots$ & \href{https://oeis.org/A005059/list}{A005059}\\
\cline{2-5}
& 1/2& 1 &  $ 0$  & $0, 1, 12, 112, 960, 7936, 64512, 520192, 4177920, \cdots$  & \href{https://oeis.org/A016152/list}{A016152} \\ 
\cline{2-5}
&$1$ &  1  &  $ 1$ & $1, 16, 201, 2336, 26321, 292656, 3234841, 35661376, 392665761, \cdots$ & \href{https://oeis.org/A016165/list}{A016165}\\
\cline{2-5}
&$4$ & 1 &  $ 0$ & $ 0, 1, 20, 381, 7240, 137561, 2613660, 49659541, 943531280, \cdots $ & \href{https://oeis.org/A218722/list}{A218722}\\
\hline
\end{tabular}
\caption{ Some $\mathds{W}_{f_{isw}}^s(n,k, m)$  with corresponding  OEIS sequences}
\label{tab:oeis}
\end{center}
\end{table}

\section{Conclusion}
In this work, we have obtained an operator-valued generalization of the Whitney numbers of the second kind. The framework allowing this achievement is the investigation of the normal ordering problem of polynomial function $(s a^\dagger a+ [1] _f(H))^n$ where the ladder operators $a, a^\dagger$, satisfy commutation relations defining the so called the generalized Heisenberg algebra (GHA) modulated by an analytic function of the Hamiltonian $H$ of the associated quantum system, called the characteristic function of GHA. Using this operator-based method, we have presented many properties of these generalized Whitney operators, such as the recurrence formula with corresponding explicit solution, the generating function and their connection with generalized Stirling operators of the second kind obtained in \cite{ouahhabi2024generalized}. We have also investigated their Fock representation where they are represented as diagonal matrices, whose diagonal entries are termed generalized Whitney numbers of the second kind.
The framework developed here provides an elegant way to recover the Whitney numbers of the second kind by setting $(f(H)=H+1)$. It also reveals that, even in this case, the operator nature of these numbers is preserved, as they are expressed as multiples of the identity operator, with the standard Whitney numbers serving as the corresponding multiplicative factors. Furthermore, this framework allows these numbers to be generalized to nonlinear quantum systems.
Along these lines, we have investigated in detail two interesting examples, namely the (q)-deformed quantum oscillator and the infinite square-well potential, and compare our results with those available in the literature. 
As a continuation of these results, it is interesting to investigate the generalization of the Dowling numbers by employing the generalized coherent states associated with the GHA and to provide a framework for a deeper investigation of the normal ordering problem and its related combinatorial structures \cite{ouahhabi2026}.

\section*{ORCID}
\textbf{A. Ouahhabi\,\orcidlink{0009-0004-9581-5030}}\url{https://orcid.org/0009-0004-9581-5030}\\
\textbf{A. Habib},\orcidlink{0009-0008-1179-2484}\url{https://orcid.org/0009-0008-1179-2484}\\
\textbf{E. H. Tahri\,\orcidlink{0009-0004-2418-1202}}\url{https://orcid.org/0009-0004-2418-1202}
\section*{Acknowledgment}
Two of us (A. O. and A. H.) acknowledge support from the CNRST of Morocco through the PhD Associate Scholarship (PASS).
\newpage
\renewcommand\refname{Bibliography} 
\printbibliography
\end{document}